\documentclass[conference]{IEEEtran}
\usepackage{amsmath,amsfonts}
\usepackage{algorithmic}
\usepackage{array}
\usepackage[caption=false,font=normalsize,labelfont=sf,textfont=sf]{subfig}
\usepackage{textcomp}
\usepackage{makecell} 
\usepackage{stfloats}
\usepackage{url}
\usepackage{verbatim}
\usepackage{graphicx}
\usepackage{xcolor}
\usepackage{amsmath} 
\usepackage{amsmath, amssymb, amsthm}
\usepackage{amsthm}
\usepackage{comment}
\usepackage{stfloats}
\usepackage{balance}
\usepackage{epstopdf}
\usepackage{subcaption}
\usepackage{algorithm}
\usepackage{algorithmic}
\usepackage{float}
\usepackage{varwidth}
\usepackage{boxedminipage}
\usepackage{mdframed}
\usepackage{tikz}
\usepackage{cite}
\belowdisplayskip=\abovedisplayskip
\def\BibTeX{{\rm B\kern-.05em{\sc i\kern-.025em b}\kern-.08em
    T\kern-.1667em\lower.7ex\hbox{E}\kern-.125emX}}

\usepackage{xcolor}
\usepackage{eso-pic}

\newcommand{\submissionnotice}{%
    \AddToShipoutPictureFG*{%
        \AtPageUpperLeft{%
            \raisebox{\dimexpr-4mm-\height\relax}{%
                \makebox[\paperwidth][c]{%
                    \setlength{\fboxrule}{1.2pt}%
                    \setlength{\fboxsep}{6pt}%
                    \fcolorbox{red}{white}{%
                        \parbox{\dimexpr\textwidth-15pt\relax}{%
                            \centering\color{red}\bfseries\small
                            This work has been submitted to the IEEE for possible
                            publication. Copyright may be transferred without
                            notice, after which this version may no longer be
                            accessible.
                        }%
                    }%
                }%
            }%
        }%
    }%
}

\begin{document}
\title{Covariance-Adaptive Channel Reconstruction for Multi-User Fluid Antenna Systems}

\author{
\IEEEauthorblockN{
Tharindu D. Thilakarathna$^*$, Peter J. Smith$^\dagger$,
Margreta Kuijper$^*$, Rajitha Senanayake$^*$
}
\IEEEauthorblockA{$^*$Department of Electrical and Electronic Engineering, University of Melbourne, Parkville, VIC 3010, Australia.}
\IEEEauthorblockA{$^\dagger$School of Mathematics and Statistics, Victoria University of Wellington, Wellington, New Zealand.}

}

\submissionnotice
\maketitle

\begin{abstract}
This paper focuses on channel reconstruction in a discrete fluid
antenna system (FAS) when the true spatial channel covariance is unknown.
We consider the uplink of a multi-user system where an FAS is employed
at the receiver and channel state information is limited to a subset of ports. To reconstruct the full spatial channel from
these noisy observations, we develop a Gaussian process (GP)-based framework employing three
covariance-adaptation strategies: hard likelihood-based kernel selection, soft
likelihood-based GP averaging, and leave-one-out predictive-error-based kernel selection. The
reconstructed channel and its posterior uncertainty are then utilized for port selection paired with linear minimum mean squared error (LMMSE) combining. Simulations under Rayleigh and Rician fading show that the proposed adaptive schemes approach the performance of matched-covariance GP reconstruction without requiring prior covariance knowledge.
\end{abstract}
\begin{IEEEkeywords}
Multi-user fluid antenna systems, channel reconstruction, Gaussian process,
spatial covariance adaptation.
\end{IEEEkeywords}

\section{Introduction}
Fluid antenna systems (FASs) have emerged as a promising paradigm for
next-generation wireless communications by exploiting spatial channel
variations through dynamic antenna-port selection, enabling
diversity and multiplexing gains within a compact antenna aperture
\cite{ma,Wong_FCN_2022}.
A key challenge in realizing the potential of FASs is channel acquisition.
In a discrete FAS containing a large number of candidate ports,
estimating the channel at every port can result in excessive pilot
overhead and acquisition time, particularly when only a limited number
of radio frequency (RF) chains are available. 
Moreover, channel state
information (CSI) must be acquired within the channel coherence time to enable dynamic port selection. Therefore, reconstructing the channels at unobserved ports from measurements at only a small subset of ports is highly desirable.

Several approaches have been proposed to reduce channel acquisition
overhead in FASs. For single-user FASs, sparse channel estimation
methods \cite{cs,mmcsi,spar_exploit} exploit a limited
number of dominant propagation paths. However, their effectiveness can
degrade in channels with richer scattering. In such environments, Gaussian process (GP)-based
methods \cite{sbar,stgp,jitter} provide promising results by
exploiting spatial channel correlation to reconstruct the channels at
unobserved ports. Furthermore, oversampling-based \cite{oversample} channel reconstruction has also been investigated for single-user FASs.

In multi-user (MU) settings, the existing works include linear minimum mean squared error
(LMMSE)-based channel estimation \cite{lmmse_rich} and,
more recently, a learning-based channel reconstruction framework
\cite{ML_2026_CE}. Both  rely on sequential port measurements which increase  CSI acquisition time. As a solution, GP-based channel reconstruction
offers an attractive alternative, as it can infer the channels at
unobserved ports from measurements collected at only a small subset of
ports by exploiting spatial correlation. However, existing GP-based
approaches have mainly focused on single-user FASs
\cite{stgp,jitter} and assume a prescribed spatial channel covariance model.

In this paper, we consider a MU FAS where the true spatial covariance is unknown. Unlike \cite{sbar}, which employs offline likelihood-based kernel selection using multiple channel realizations, we develop a covariance-adaptive GP framework that selects spatial kernels online from current noisy port observations, enabling adaptation to changing spatial covariance. The reconstructed full channel and its posterior uncertainty are subsequently used for port selection and LMMSE combining. The main contributions are summarized as follows:
\begin{itemize}
    \item We propose three spatial covariance adaptation methods for GP-based channel reconstruction, namely, hard likelihood-based kernel selection using observation
likelihood, soft likelihood-based GP averaging, and leave-one-out-based kernel selection
using predictive error.

    \item Next, we develop an uncertainty-aware port selection strategy that
    incorporates the GP  error covariance when evaluating
    candidate port sets under LMMSE combining.

    \item Finally, we analyze the computational complexity and evaluate the
    proposed methods in terms of channel reconstruction mean squared
    error (MSE) and achievable sum rate under Rayleigh and Rician fading.
\end{itemize}

\section{System Model}

We consider the uplink of a MU communication
system in which $U$ single-antenna transmitters communicate
with  a two-dimensional (2D) discrete
fluid antenna system (FAS), as illustrated in Fig.~1.
The FAS employs a  pixel-based architecture \cite{Zhang_IOJAP_2025},
in which the  surface is arranged as a rectangular
grid of $M$ columns and $N$ rows, resulting in
a total of $M_{\mathrm{full}}=MN$ candidate antenna ports.
The receiver employs $Q_{\mathrm{RF}}=\max(G,L)$ RF chains,
where $G$ and $L$ denote the numbers of ports used for
channel observation and data reception, respectively.
The horizontal and vertical inter-port spacings are denoted by $\delta_x$ and $\delta_y$,
respectively. All  distances are normalized by the
carrier wavelength.
The full channel matrix between the $U$ transmitters and the receiving FAS is
$
    \mathbf H_{\mathrm{full}}
    =
    \left[
        \mathbf h_1,
        \mathbf h_2,
        \ldots,
        \mathbf h_U
    \right]
    \in
    \mathbb C^{M_{\mathrm{full}}\times U},
    \label{eq:full_channel_matrix}
$
where
$\mathbf h_u\in\mathbb C^{M_{\mathrm{full}}\times 1}$
denotes the channel vector between transmitter $u$ and all candidate FAS
ports, ordered row-wise.
\begin{figure}[tbp]
    \centering
    \includegraphics[width=0.40\textwidth,height=5.1cm]{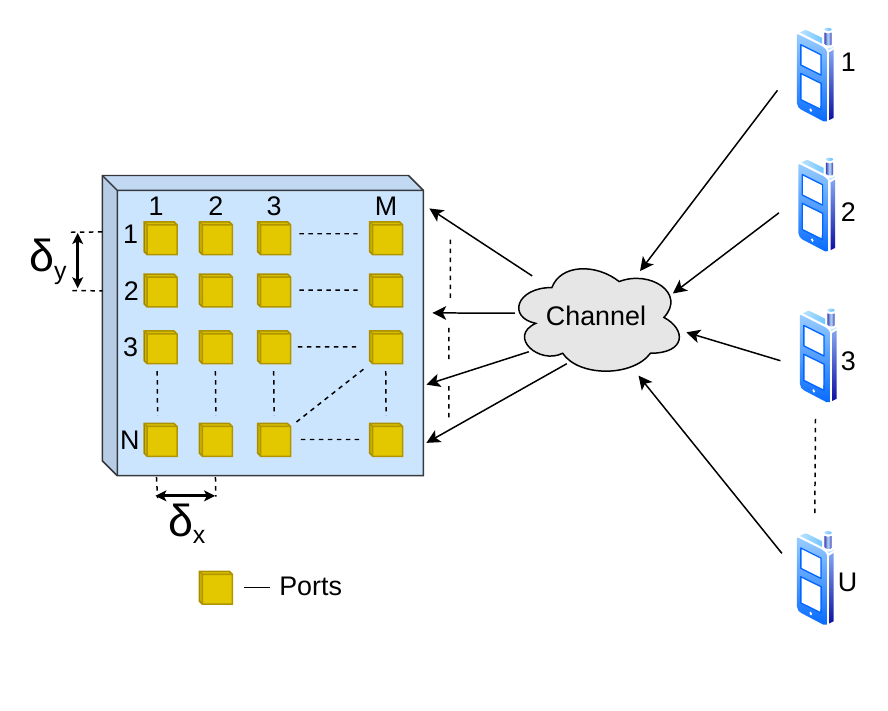} 
    \caption{System model with $U$ single antenna transmitters and a 2D discrete fluid antenna receiver.}
\end{figure}
For the considered MU 2D FAS, the channel between transmitter $u$
and the $i$-th FAS port is modeled under Rician fading as
\begin{equation}
    h_{i,u}
    =
    \sqrt{\frac{\beta_u K_u}{K_u+1}}\,a_{i,u}
    +
    \sqrt{\frac{\beta_u}{K_u+1}}
    \left[
        \mathbf R_{\mathrm{RBC}}^{1/2}\mathbf z_u
    \right]_i,
    \label{eq:rician_channel}
\end{equation}
where $\beta_u=\mathbb E[|h_{i,u}|^2]$ is the average channel
gain of transmitter $u$, $K_u$  the corresponding Rician $K$-factor,
and
   $\mathbf z_u
    \sim
    \mathcal{CN}
    \left(
        \mathbf 0,
        \mathbf I_{M_{\mathrm{full}}}
    \right)
$
is the non-line-of-sight
(NLoS) component. 
$\mathbf R_{\mathrm{RBC}}$
denotes the spatial correlation matrix of the NLoS
component.
The LoS steering component between transmitter $u$ and the $i$-th FAS port
is modeled as
$
\small
a_{i,u}
=
e^{j2\pi\left[
    (p_i-1)\delta_x\sin\theta_u\sin\phi_u
    +
    (q_i-1)\delta_y\cos\theta_u
\right]},
$
where $p_i\in\{1,\ldots,M\}$ and
$q_i\in\{1,\ldots,N\}$ denote the column and row indices of the
$i$-th FAS port, respectively. Moreover, $\theta_u$ and $\phi_u$
denote the elevation and azimuth angles-of-arrival of transmitter $u$,
respectively.\footnote{To isolate the impact of unknown spatial correlation, we assume that $\beta_u$, $K_u$, $\theta_u$, and $\phi_u$ are available at the receiver. Preliminary work shows that these parameters can also be estimated accurately as an addition to the proposed methodology.}
For a given scattering environment, the spatial correlation matrix
$\mathbf R_{\mathrm{RBC}}$ is generated using a clustered ray-based
channel (RBC) model \cite{rbc}. Specifically,
\begin{equation}
    \mathbf R_{\mathrm{RBC}}
    =
    \sum_{c=1}^{N_{\mathrm c}}
    \sum_{s=1}^{N_{\mathrm s}}
    \rho_{c,s}
    \mathbf v_{c,s}\mathbf v_{c,s}^{H},
    \label{eq:rbc_covariance}
\end{equation}
where $N_{\mathrm c}$ is the number of scattering clusters,
$N_{\mathrm s}$ is the number of subrays per cluster,
$\rho_{c,s}$ is the power of the $(c,s)$-th subray, and
$\mathbf v_{c,s}\in
\mathbb C^{M_{\mathrm{full}}\times 1}$
denotes its spatial steering vector, whose $i$-th element is
$
\small
[\mathbf v_{c,s}]_i
=
e^{j2\pi\left[
(p_i-1)\delta_x\sin\theta_{c,s}\sin\phi_{c,s}
+
(q_i-1)\delta_y\cos\theta_{c,s}
\right]},
$
where $\theta_{c,s}$ and $\phi_{c,s}$ denote the elevation and
azimuth angles of the $(c,s)$-th subray.
The  model in (2) provides a physically based ensemble of 
correlation matrices representing different scattering environments. This
allows the proposed methods to be evaluated when the true spatial correlation does not necessarily follow simplified analytical correlation
models commonly assumed for reconstruction, e.g., Bessel-function- or
sinc-based models. Hence, $\mathbf R_{\mathrm{RBC}}$ is used as the true
spatial correlation for channel generation, while the receiver has no
prior knowledge of it.

We next describe the channel acquisition procedure. To limit the CSI
acquisition overhead, the receiver observes  $G$ out of 
$M_{\mathrm{full}}$  ports, where $G\ll M_{\mathrm{full}}$.
Let
$\mathcal X=\{\omega_1,\omega_2,\ldots,\omega_G\}$
denote the observation port set, and let
\mbox{$\mathbf H=\mathbf H_{\mathrm{full}}(\mathcal X,:)
\in\mathbb C^{G\times U}$}
denote the corresponding channel matrix.
During channel acquisition, the $U$ transmitters send orthogonal pilot
sequences over $C$ time slots. Let
$\boldsymbol{\Phi}\in\mathbb C^{C\times U}$
denote the pilot matrix satisfying
$\boldsymbol{\Phi}^{H}\boldsymbol{\Phi}=C\mathbf I_U$,
where $(\cdot)^H$ denotes the Hermitian transpose and $C\geq U$.
The received pilot signal at the $G$ observed ports is
$
    \mathbf Y
    =
    \sqrt{P}\,
    \mathbf H
    \boldsymbol{\Phi}^{T}
    +
    \mathbf N,
$
where $P$ denotes the transmit power of each transmitter and
$\mathbf N\in\mathbb C^{G\times C}$ denotes the additive noise,
with independent and identically
distributed (i.i.d.) $\mathcal{CN}(0,N_0)$ entries.
Following pilot transmission, the least-squares (LS) estimate of the observed channels
is obtained as
$
    \widehat{\mathbf H}
    =
    \frac{1}{C\sqrt P}
    \mathbf Y\boldsymbol{\Phi}^{*}
    =
    \mathbf H+\mathbf N_{\mathrm{LS}},
$
where $\mathbf N_{\mathrm{LS}}\in\mathbb C^{G\times U}$ denotes the
equivalent LS estimation noise, whose entries are i.i.d. as
$\mathcal{CN}(0,\sigma_{\mathrm{LS}}^2)$, with
$\sigma_{\mathrm{LS}}^2=\frac{N_0}{CP}$, and $(\cdot)^*$ denotes complex
conjugation. Since the FAS channels are spatially correlated, the
limited noisy observations in $\widehat{\mathbf H}$ can be exploited
to reconstruct  channels at  unobserved ports using GP regression
\cite{stgp,jitter,sbar}.

\section{Channel Reconstruction}
\label{sec:gp_reconstruction}

\subsection{Observation Port Selection}
\label{subsec:observation_selection}
Before performing GP reconstruction, the set of $G$ observation ports
must be determined. We employ the max-span observation (MSO) strategy, based on the max-span port selection algorithm demonstrated in \cite{icc26} to achieve better performance against other port selection methods.
MSO selects spatially well-separated ports using only the FAS geometry. This approach is
motivated by the fact that spatially separated ports generally provide more diverse
spatial information for reconstructing the unobserved channels.
For each candidate $G$-port subset, the pairwise Euclidean distances between
all pairs of ports within the subset are computed and sorted in ascending
order. The subsets are ranked by
first comparing their minimum pairwise distances; if a tie occurs, the
next smallest distances are compared successively. The observation-port set $\mathcal{X}$ is chosen from the highest-ranked
subsets. If multiple subsets attain the same highest rank, one of them is
selected uniformly at random. Since MSO depends only on
the fixed FAS geometry, it can be performed offline without prior CSI.
The selected set $\mathcal X$ is then used to obtain
$\widehat{\mathbf H}$ for GP reconstruction.

\subsection{GP-Based Channel Reconstruction}
\label{subsec:gp_reconstruction}

After selecting the observation ports using MSO, we reconstruct
$\mathbf H_{\mathrm{full}}$ using GP regression. For transmitter $u$,
the deterministic LoS component over all FAS ports is
$
\boldsymbol{\mu}_{u,\mathrm{full}}
=
\sqrt{\frac{\beta_uK_u}{K_u+1}}
[
a_{1,u},a_{2,u},\ldots,a_{M_{\mathrm{full}},u}
]^T,
$
and the covariance matrix of the NLoS component assumed by the GP
reconstruction is $\eta_u\mathbf R$, where
$\eta_u=\beta_u/(K_u+1)$ and $\mathbf R$ denotes the spatial correlation
matrix employed by the GP model, which is not necessarily the true spatial
correlation matrix, $\mathbf R_{\mathrm{RBC}}$.
Let
$
\mathcal X_*=\{i:i=1,\ldots,M_{\mathrm{full}}\}
$
denote the indices of all FAS ports. For transmitter $u$, the noisy
observed channel vector is
$
\mathbf y_u=[\widehat{\mathbf H}]_{:,u}.
$
Let $\overline{\boldsymbol{\mu}}_u = \boldsymbol{\mu}_{u,\mathrm{full}}(\mathcal X)$ denote the LoS component of transmitter $u$ over the
observed ports. Prior to GP reconstruction, the known LoS component is
removed as
$
\widetilde{\mathbf y}_u
=
\mathbf y_u-\overline{\boldsymbol{\mu}}_u.
\label{eq:zero_mean_observation}
$
Let
$
\mathbf g_u
=
\mathbf h_u-\boldsymbol{\mu}_{u,\mathrm{full}}
$
denote the NLoS component of the full channel vector of  transmitter $u$. The joint
distribution of the  observation vector
$\widetilde{\mathbf y}_u$ and $\mathbf g_u$ is \cite{stgp}
\begin{equation}
\begin{bmatrix}
\widetilde{\mathbf y}_u\\
\mathbf g_u
\end{bmatrix}
\sim
\mathcal{CN}
\left(
\mathbf 0,
\begin{bmatrix}
\eta_u\mathbf R(\mathcal X,\mathcal X)
+\sigma_{\mathrm{LS}}^2\mathbf I_G
&
\eta_u\mathbf R(\mathcal X,\mathcal X_*)
\\
\eta_u\mathbf R(\mathcal X_*,\mathcal X)
&
\eta_u\mathbf R(\mathcal X_*,\mathcal X_*)
\end{bmatrix}
\right).
\label{eq:gp_joint}
\end{equation}
Conditioned on $\widetilde{\mathbf y}_u$, the posterior distribution of
the NLoS channel component is given by
$
\mathbf g_u\mid\widetilde{\mathbf y}_u
\sim
\mathcal{CN}
\left(
\widehat{\mathbf g}_u,
\boldsymbol{\Sigma}^{\mathrm{post}}_u
\right),
$
where the posterior mean is
{\small
\begin{equation}
\widehat{\mathbf g}_u
=
\eta_u\mathbf R(\mathcal X_*,\mathcal X)
\left[
\eta_u\mathbf R(\mathcal X,\mathcal X)
+
\sigma_{\mathrm{LS}}^2\mathbf I_G
\right]^{-1}
\widetilde{\mathbf y}_u,
\label{eq:gp_reconstruction}
\end{equation}}
and the posterior error covariance is

{\small
\begin{align}
\boldsymbol{\Sigma}^{\mathrm{post}}_u
&=
\eta_u\mathbf R(\mathcal X_*,\mathcal X_*)
-
\eta_u\mathbf R(\mathcal X_*,\mathcal X)
\left[
\eta_u\mathbf R(\mathcal X,\mathcal X)
+
\sigma_{\mathrm{LS}}^2\mathbf I_G
\right]^{-1}
\nonumber\\
&\qquad\times
\eta_u\mathbf R(\mathcal X,\mathcal X_*).
\label{eq:gp_posterior_covariance}
\end{align}}
\par\noindent
The posterior covariance quantifies reconstruction
uncertainty and is used for port selection in Section V.
The reconstructed channel is
$\widehat{\mathbf h}_u=
\boldsymbol{\mu}_{u,\mathrm{full}}+
\widehat{\mathbf g}_u$, yielding
$\widehat{\mathbf H}_{\mathrm{full}}=
[\widehat{\mathbf h}_1,\ldots,
\widehat{\mathbf h}_U]$.\footnote{We assume that the transmitter channels are i.i.d.; therefore, GP reconstruction can be performed independently for each transmitter.}
Channel reconstruction under Rayleigh fading follows by setting $K_u=0$, giving
$\boldsymbol{\mu}_{u,\mathrm{full}}=\mathbf 0$
and $\eta_u=\beta_u$.
Since the true spatial correlation matrix
$\mathbf R_{\mathrm{RBC}}$ is unavailable at the receiver,
we next develop adaptive kernel-selection methods
to infer a suitable spatial correlation model
directly from noisy port observations.

\section{Adaptive Kernel Selection}
\label{sec:adaptive_kernel}
Rather than directly estimating the full spatial correlation matrix, which requires more measurements for accurate estimation, we adopt the well-known Jakes parametric correlation model. The Jakes spatial correlation model provides a sensible
choice due to its widespread use and the fact that RBC channels approach
Rayleigh fading as the number of rays increases. We therefore determine a suitable Jakes kernel directly from the available
noisy channel observations.
Specifically, the $(i,j)$-th element of the spatial correlation kernel
associated with parameter $\alpha$ is defined as
$
[\mathbf R(\alpha)]_{i,j}=J_0(\alpha D_{i,j}),
$
where $J_0(\cdot)$ denotes the zeroth-order Bessel function of the first kind
and $D_{i,j}$ denotes the Euclidean distance between the $i$-th and $j$-th
FAS ports.
We consider a finite set of candidate kernel parameters, which is given by
$
\mathcal A_{\alpha}
=
\{\alpha_1,\alpha_2,\ldots,\alpha_Q\},
$
where $Q$ denotes the total number of candidate kernels. The spatial
correlation matrix associated with the $q$-th candidate is denoted by
$\mathbf R_q=\mathbf R(\alpha_q)$, for $q=1,\ldots,Q$.
The kernel-selection procedures are applied to the zero-mean
observations $\widetilde{\mathbf y}_u$ defined in
Section~\ref{subsec:gp_reconstruction}. Under the $q$-th candidate
kernel, the covariance matrix of the noisy observations of transmitter
$u$ is given by
$
\mathbf C_{q,u}
=
\eta_u\mathbf R_q(\mathcal X,\mathcal X)
+
\sigma_{\mathrm{LS}}^2\mathbf I_G.
$
Based on these candidate kernels, we develop three
covariance adaptation strategies, namely, hard likelihood-based kernel selection,
soft likelihood-based GP averaging, and leave-one-out predictive
kernel selection, as described in the following.

\subsection{Hard Likelihood-Based Kernel Selection}
\label{subsec:hard_kernel}
Motivated by the likelihood-based kernel selection in \cite{sbar},
we adapt this approach for online kernel selection using the current
noisy port observations across multiple transmitters.
Under the $q$-th candidate kernel, the zero-mean observation vector
for transmitter $u$ is modeled as
$\widetilde{\mathbf y}_u \sim
\mathcal{CN}(\mathbf 0,\mathbf C_{q,u})$.
Assuming independent transmitter channels and omitting terms
independent of $q$, the joint log-likelihood score associated with candidate kernel $\mathbf R_q$ is given by

\begin{equation}
    \mathcal L_q
    =
    -
    \sum_{u=1}^{U}
    \left[
        \log\det(\mathbf C_{q,u})
        +
        \widetilde{\mathbf y}_u^{H}
        \mathbf C_{q,u}^{-1}
        \widetilde{\mathbf y}_u
    \right].
    \label{eq:hard_likelihood}
\end{equation}
The hard method selects the candidate index as
$
    q_{\mathrm H}^{\star}
    =
    \arg\max_{q\in\{1,\ldots,Q\}}
    \mathcal L_q,
$
and the corresponding kernel parameter is
$
    \widehat{\alpha}_{\mathrm H}
    =
    \alpha_{q_{\mathrm H}^{\star}}.
    \label{eq:hard_alpha}
$
The selected spatial correlation matrix $
    \mathbf R_{\mathrm H}
    =
    \mathbf R_{q_{\mathrm H}^{\star}}
$
is then used in  GP reconstruction.
Thus, the hard method retains only the  spatial correlation
kernel that provides the largest likelihood for the  channel
measurements.

\subsection{Soft Likelihood-Based GP Averaging}
\label{subsec:soft_kernel}

The hard likelihood approach discards all candidates except the one having the
largest likelihood. However, when several candidate kernels provide
similar likelihood values, retaining information from multiple
candidates may be beneficial. Therefore, the soft approach assigns a
likelihood-based weight to every candidate kernel.
Using the likelihood scores in \eqref{eq:hard_likelihood}, the
normalized weight assigned to the $q$-th candidate is
$
w_q =
\frac{e^{(\mathcal L_q-\mathcal L_{\max})}}
{\sum_{r=1}^{Q}e^{(\mathcal L_r-\mathcal L_{\max})}},
$
where
$
    \mathcal L_{\max}
    =
    \max_{q\in\{1,\ldots,Q\}}\mathcal L_q
$. The weights satisfy
$
    w_q\geq0,$
and
    $\sum_{q=1}^{Q}w_q=1.
$
Unlike the hard method, the soft approach performs GP reconstruction
separately for every candidate kernel. For the $q$-th kernel, the
posterior mean of the NLoS component of transmitter $u$ is
$
    \widehat{\mathbf g}_{q,u}
    =
    \eta_u
    \mathbf R_q(\mathcal X_{*},\mathcal X)
    \mathbf C_{q,u}^{-1}
    \widetilde{\mathbf y}_u.
$    
The posterior  covariance is
\begin{align}
    \boldsymbol{\Sigma}_{q,u}
    &=
    \eta_u
    \mathbf R_q(\mathcal X_{*},\mathcal X_{*})
    \nonumber\\
    &\quad-
    \eta_u
    \mathbf R_q(\mathcal X_{*},\mathcal X)
    \mathbf C_{q,u}^{-1}
    \eta_u
    \mathbf R_q(\mathcal X,\mathcal X_{*}).
    \label{eq:soft_candidate_covariance}
\end{align}
The soft posterior mean is obtained by likelihood-weighted
averaging as
$\bar{\mathbf g}_{\mathrm S,u}
=\sum_{q=1}^{Q}w_q\widehat{\mathbf g}_{q,u}$.
We average posterior means rather than correlation matrices
since GP reconstruction depends nonlinearly on
$\mathbf C_{q,u}^{-1}$.
The soft posterior covariance accounts for both within-kernel
uncertainty and variation among posterior means.
For the $q$-th candidate,
$\mathbb E[\mathbf g_u\mathbf g_u^H
\mid\widetilde{\mathbf y}_u,\mathbf R_q]
=\boldsymbol{\Sigma}_{q,u}
+\widehat{\mathbf g}_{q,u}
\widehat{\mathbf g}_{q,u}^H$.
Averaging these second moments using $w_q$ and applying
$\operatorname{Cov}(\mathbf g_u\mid\widetilde{\mathbf y}_u)
=\mathbb E[\mathbf g_u\mathbf g_u^H
\mid\widetilde{\mathbf y}_u]
-\bar{\mathbf g}_{\mathrm S,u}
\bar{\mathbf g}_{\mathrm S,u}^H$,
where $\mathbb E[\mathbf g_u\mid\widetilde{\mathbf y}_u]
=\bar{\mathbf g}_{\mathrm S,u}$,
the soft posterior covariance is

\begin{equation}
\boldsymbol{\Sigma}_{\mathrm S,u}
=
\sum_{q=1}^{Q}
w_q
\left(
\boldsymbol{\Sigma}_{q,u}
+
\widehat{\mathbf g}_{q,u}
\widehat{\mathbf g}_{q,u}^{H}
\right)
-
\overline{\mathbf g}_{\mathrm S,u}
\overline{\mathbf g}_{\mathrm S,u}^{H}.
\end{equation}
The resulting soft posterior covariance is likewise used to account for
reconstruction uncertainty during the port selection stage.
Then under soft averaging, the reconstructed channel vector for transmitter $u$ is given by
$
    \widehat{\mathbf h}_{u}
    =
    \boldsymbol{\mu}_{u,\mathrm{full}}
    +
    \bar{\mathbf g}_{\mathrm S,u}.
$
Repeating the procedure for all $U$ transmitters gives the reconstructed
channel matrix associated with the soft approach.

\subsection{Leave-One-Out Predictive Kernel Selection}
\label{subsec:loo_kernel}

As an alternative to likelihood-based kernel selection,
we consider a leave-one-out (LOO) method based on
prediction error. For each observed port $\omega_g$,
we exclude its observation and use the remaining
$G-1$ observations to predict its channel.
Let $\mathcal X_{-g}=\mathcal X\setminus\{\omega_g\}$
denote the remaining ports and
$\widetilde{\mathbf y}_{-g,u}$ their corresponding
observations. Under candidate kernel $\mathbf R_q$,
the excluded NLoS channel component is predicted as

\begin{equation}
\small
\widehat{y}_{q,g,u}^{(-g)}
=
\eta_u
\mathbf R_q(\omega_g,\mathcal X_{-g})
\left[
\eta_u
\mathbf R_q(\mathcal X_{-g},\mathcal X_{-g})
+
\sigma_{\mathrm{LS}}^2\mathbf I_{G-1}
\right]^{-1}
\widetilde{\mathbf y}_{-g,u}.
\label{eq:loo_prediction}
\end{equation}
This procedure is repeated by excluding each of the $G$ observed ports
in turn. The predictive MSE associated with candidate
kernel $\mathbf R_q$ is then
\mbox{$E_q^{\mathrm{LOO}}=\frac{1}{UG}\sum_{u,g}
|[\widetilde{\mathbf y}_u]_g-\widehat{y}_{q,g,u}^{(-g)}|^2$},
where $u=1,\ldots,U$ and $g=1,\ldots,G$.
The candidate kernel that minimizes the predictive MSE is 
$
    q_{\mathrm{LOO}}^{\star}
    =
    \arg\min_{q\in\{1,\ldots,Q\}}
     E_q^{\mathrm{LOO}}.
$
The corresponding kernel parameter is
$\widehat{\alpha}_{\mathrm{LOO}}
    =
    \alpha_{q_{\mathrm{LOO}}^{\star}},
$
and the selected spatial correlation matrix is
$
    \mathbf R_{\mathrm{LOO}}
    =
    \mathbf R_{q_{\mathrm{LOO}}^{\star}}.$
The selected kernel is then used for GP reconstruction as described in
Section~III.

\subsection{Computational Complexity}
\label{subsec:complexity}
The overall computational complexities are summarized in Table~I. For HL,
$\mathcal O(QUG^3)$ arises from likelihood evaluation, followed by a single
GP reconstruction of complexity $\mathcal O(UM_{\mathrm{full}}G^2)$. SL performs GP reconstruction for all $Q$ candidate kernels, giving an
additional factor of $Q$ in the GP reconstruction cost, while LOO incurs
$\mathcal O(QUG^4)$ from repeated leave-one-out predictions followed by a
single GP reconstruction. 
Overall, HL is the least complex, while LOO and SL incur higher kernel-selection and reconstruction costs, respectively.

\begin{table}[t]
\vspace*{5pt}
\centering
\caption{Computational Complexity of the Proposed Schemes}
\label{tab:complexity}
\renewcommand{\arraystretch}{1.4}
\begin{tabular}{l c}
\hline
\textbf{Scheme} & \textbf{Overall Complexity} \\
\hline
Hard likelihood (HL)
& $\mathcal O\!\left(QUG^3+UM_{\mathrm{full}}G^2\right)$ \\

Soft likelihood (SL)
& $\mathcal O\!\left(QUG^3+QUM_{\mathrm{full}}G^2\right)$ \\

Leave-one-out (LOO)
& $\mathcal O\!\left(QUG^4+UM_{\mathrm{full}}G^2\right)$ \\
\hline
\end{tabular}
\end{table}

\section{Port Selection under Reconstructed CSI}
\label{sec:port_selection}
After reconstructing the full channel matrix
$\widehat{\mathbf H}_{\mathrm{full}}$, the receiver selects $L$ ports
from the $M_{\mathrm{full}}$ candidate ports, where $L\geq U$.
Let $\mathcal S \subseteq \{1,\ldots,M_{\mathrm{full}}\}$, with
$|\mathcal S|=L$, denote a candidate set of selected ports, and let
$\widehat{\mathbf H}_{\mathcal S}$ denote the corresponding rows of
$\widehat{\mathbf H}_{\mathrm{full}}$. In this paper we consider LMMSE combining \cite{heath2018foundations} and the LMMSE combining matrix is given by
$
\mathbf W_{\mathcal S}
=
\left(
\widehat{\mathbf H}_{\mathcal S}
\widehat{\mathbf H}_{\mathcal S}^{H}
+
\frac{N_0}{P}\mathbf I_L
\right)^{-1}
\widehat{\mathbf H}_{\mathcal S},
$
where
$\mathbf W_{\mathcal S}=[\mathbf w_1,\mathbf w_2,\ldots,\mathbf w_U]$,
and $\mathbf w_u\in\mathbb C^{L\times 1}$ denotes the combining
vector corresponding to transmitter $u$.
To account for reconstruction uncertainty, let
$\boldsymbol{\Sigma}^{\mathrm{post}}_u$ denote the posterior error
covariance of transmitter $u$, and define
$
\boldsymbol{\Sigma}^{\mathrm{post}}_{u,\mathcal S}
=
\boldsymbol{\Sigma}^{\mathrm{post}}_u(\mathcal S,\mathcal S).
$ For the hard and LOO schemes,
$\boldsymbol{\Sigma}^{\mathrm{post}}_u$ is obtained by substituting
the selected kernel into \eqref{eq:gp_posterior_covariance}, while the soft scheme uses
$\boldsymbol{\Sigma}_{\mathrm S,u}$ in
(8). The total reconstruction-error power seen at the output of the combiner
for transmitter $u$ is 
$
\xi_u(\mathcal S)
=
\sum_{j=1}^{U}
\mathbf w_u^{H}
\boldsymbol{\Sigma}^{\mathrm{post}}_{j,\mathcal S}
\mathbf w_u,
\label{eq:projected_uncertainty}
$
where each term represents the reconstruction uncertainty of transmitter
$j$ projected onto the combining vector of transmitter $u$. We develop an uncertainty-aware signal-to-interference plus-noise ratio (SINR) metric that incorporates this  uncertainty into the evaluation of candidate port sets, thereby accounting for both the reconstructed channel and its associated uncertainty.
The resulting uncertainty-aware SINR for transmitter $u$ is
\begin{equation}
\resizebox{0.98\columnwidth}{!}{$\displaystyle
\widehat{\mathrm{SINR}}_u(\widehat{\mathbf H}_{\mathcal S})
=
\frac{
P|\mathbf w_u^H\widehat{\mathbf h}_{\mathcal S,u}|^2
}{
P\sum_{j\neq u}|\mathbf w_u^H\widehat{\mathbf h}_{\mathcal S,j}|^2
+P\xi_u(\mathcal S)+N_0\|\mathbf w_u\|^2
}.
$}
\label{eq:uncertainty_aware_sinr}
\end{equation}
where $\widehat{\mathbf h}_{\mathcal S,u}$ denotes
the reconstructed channel vector of transmitter
$u$ over $\mathcal S$. The estimated sum rate is
$
\widehat R(\widehat{\mathbf H}_{\mathcal S})
=
B\sum_{u=1}^{U}
\log_2\left(
1+\widehat{\mathrm{SINR}}_u
(\widehat{\mathbf H}_{\mathcal S})
\right),
$
where $B$ denotes the system bandwidth.
Optimal port selection requires evaluating all
$\binom{M_{\mathrm{full}}}{L}$ port combinations,
which incurs high computational complexity.
Hence, we adopt the low-complexity max-span port selection algorithm (MS) in \cite{icc26}.
Using the same ranking procedure as MSO,
MS ranks all $L$-port subsets according to
their sorted pairwise-distance profiles.
The first $f$ highest-ranked subsets form
$\mathcal C_f$, where $f$ determines the
number of candidate sets evaluated.
The selected port set is
$
\mathcal S^\star =
\arg\max_{\mathcal S\in\mathcal C_f}
\widehat R(\widehat{\mathbf H}_{\mathcal S}).
$

\section{Numerical Results}

\label{sec:numerical_results}
\setlength{\dblfloatsep}{-0.06cm plus 1pt minus 1pt}
\begin{figure*}[t!]
    \centering
    \subfloat[]{
        \includegraphics[width=0.33\textwidth,height=5.2cm]{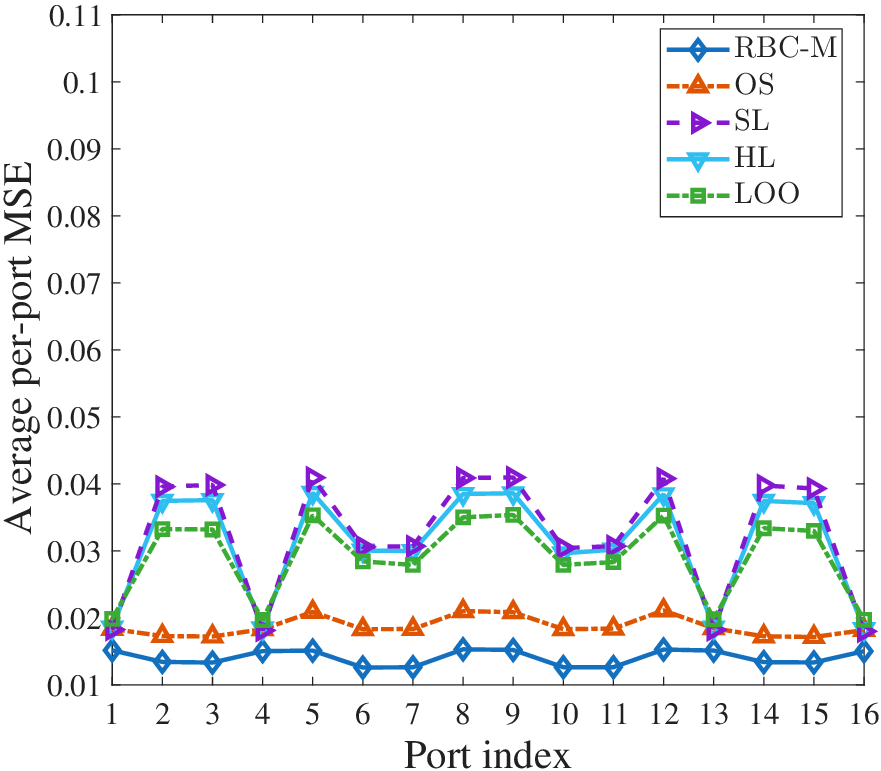}
    }
    \hspace{0.04\textwidth}
    \subfloat[]{
        \includegraphics[width=0.33\textwidth,height=5.2cm]{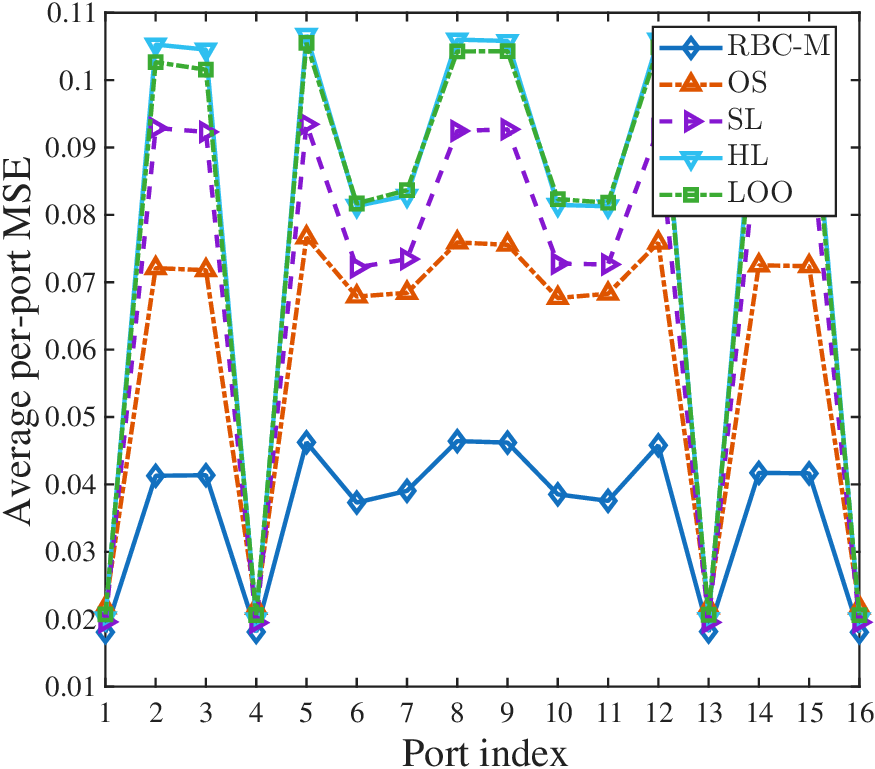}
    }

    \caption{Average per-port MSE vs. port index for a $4 \times 4$ FAS with $G=5$, $L=U=4$ under Rician fading for (a) $d=0.2$ and (b) $d=0.5$.}
\end{figure*}

\begin{figure*}[t!]
    \centering
    \subfloat[]{
        \includegraphics[width=0.33\textwidth,height=5.2cm]{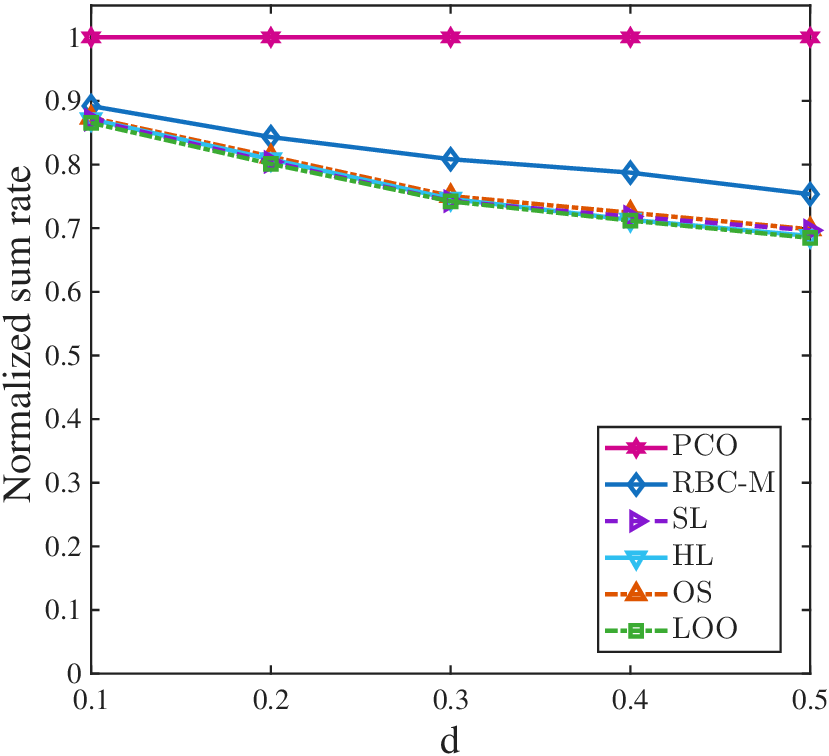}
    }
    \hspace{0.04\textwidth}
    \subfloat[]{
        \includegraphics[width=0.33\textwidth,height=5.2cm]{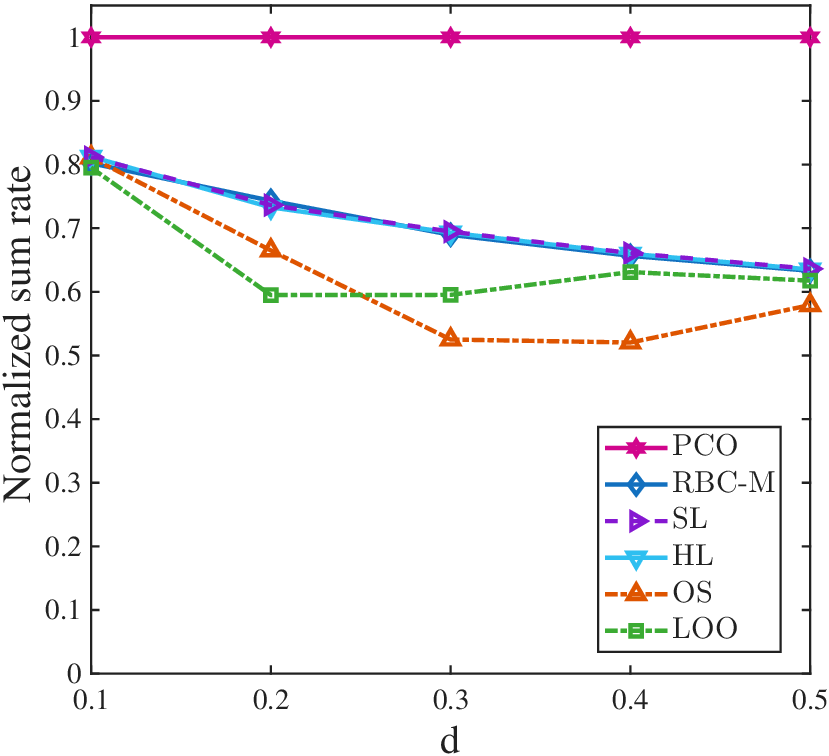}
    }

    \caption{Normalized sum rate vs. $d$ for a $4 \times 4$ FAS with $G=5$, $L=U=4$ using MS $(f=364)$ under (a) Rician fading and (b) Rayleigh fading.}
\end{figure*}
In this section, we evaluate the proposed adaptive kernel-selection
schemes in terms of channel reconstruction accuracy and the resulting
MU FAS sum rate performance. The observation ports are selected
using the MSO strategy. For channel reconstruction, the proposed HL, SL, and LOO schemes, which are
practically feasible since they use only the available noisy port
observations, are compared with matched-covariance GP reconstruction
(RBC-M) and an oracle selection (OS) benchmark. 
The OS selects the candidate kernel having the minimum element-wise
mean absolute error (MAE) with respect to the true spatial correlation matrix $\mathbf R_{\mathrm{RBC}}$, i.e.,
\mbox{$q_{\mathrm{or}}=\arg\min_{q\in\{1,\ldots,Q\}}
\frac{1}{M_{\mathrm{full}}^2}
\sum_{i,j=1}^{M_{\mathrm{full}}}
|[\mathbf R_{\mathrm{RBC}}-\mathbf R_q]_{i,j}|$}.
RBC-M performs GP
reconstruction using the true spatial correlation matrix
$\mathbf R_{\mathrm{RBC}}$.  Hence, both RBC-M and OS are used as benchmarks. For the sum rate evaluation, port selection over the reconstructed
full channel is performed using MS, with the candidate budget $f$ set to
$20\%$ of the total number of possible $L$-port combinations. We
additionally consider perfect CSI optimal (PCO) port selection as a
benchmark, which uses perfect CSI and performs an exhaustive search over all possible port selections to find the optimal.

In all simulations, the true spatial correlation matrix
$\mathbf R_{\mathrm{RBC}}$ is generated using the clustered ray-based
model in \eqref{eq:rbc_covariance}. Following the angular model in
\cite{rbc}, the azimuth and elevation angles of the
$(c,s)$-th ray are generated as
$
\phi_{c,s}=\phi_c+\Delta_{c,s},
$ $
\theta_{c,s}=\theta_c+\delta_{c,s},
$
where $\phi_c$ and $\theta_c$ denote the cluster-center azimuth and
elevation angles, respectively, while $\Delta_{c,s}$ and
$\delta_{c,s}$ denote the corresponding subray offsets. Specifically,
$
\phi_c\sim\mathcal{WN}(0,\sigma_{\mathrm c}^{2}),
$ $
\theta_c-\frac{\pi}{2}
\sim\mathrm{Lap}(1/\widehat{\sigma}_{\mathrm c}),
$
and
$
\Delta_{c,s}\sim\mathrm{Lap}(1/\sigma_{\mathrm s}),
$ $
\delta_{c,s}\sim\mathrm{Lap}(1/\widehat{\sigma}_{\mathrm s}).
$
Here, $\mathcal{WN}(\cdot,\cdot)$ denotes a wrapped-normal
distribution, i.e., a normal random variable modulo $2\pi$, while
$\mathrm{Lap}(1/\sigma)$ denotes a Laplacian distribution with density
$f(x)=(2\sigma)^{-1}\exp(-|x|/\sigma)$. The parameterization of
$\theta_c$ centers the cluster elevation angles at $\pi/2$.
We set $N_{\mathrm c}=10$ and $N_{\mathrm s}=10$, with
$\sigma_{\mathrm c}=\widehat{\sigma}_{\mathrm c}=0.4$ and
$\sigma_{\mathrm s}=\widehat{\sigma}_{\mathrm s}=0.1$ rad. These parameters yield a wide range of spatial correlation matrices, enabling a meaningful evaluation under diverse multipath propagation conditions.
The ratio between minimum and maximum cluster powers is set to
$0.01$, and the power of each cluster
is equally distributed among  $N_{\mathrm s}$ subrays.
The channel powers are normalized such that $\beta_u=1$ for all
transmitters. For Rayleigh fading, $K_u=0$ for all transmitters,
whereas for Rician fading, $K_u=10$. For the Rician LoS component,
the elevation and azimuth angles are independently generated as
$\theta_u\sim\mathcal U[0,\pi/2]$ and
$\phi_u\sim\mathcal U[0,\pi]$, respectively, where
$\mathcal U[a,b]$ denotes the uniform distribution over $[a,b]$. Furthermore, we set $\delta_x=\delta_y=d$, $P/N_0=10$ dB, and orthogonal pilots with $C=U$ are employed.
For adaptive kernel selection, we consider $Q=181$ candidate kernels,
with $\alpha_q$ uniformly spaced over $[0,8\pi]$, providing a fine grid for kernel selection.

\subsection{Channel Reconstruction Performance}
\label{subsec:reconstruction_results}

We first evaluate the channel reconstruction accuracy of the proposed
 schemes in terms of the average channel
reconstruction MSE. 
At the
$i$-th FAS port\footnote{The $i$-th FAS port is indexed row-wise as $i=(q_i-1)M+p_i$.} the MSE is defined as
$
\mathrm{MSE}_i=
\frac{1}{U}\sum_{u=1}^{U}
|h_{i,u}-\widehat h_{i,u}|^2.
$
We consider a $4\times4$ FAS with $M_{\mathrm{full}}=16$, $G=5$, $f=364,$
$L=U=4$, and  the performance is evaluated under Rician fading. For this value of $G$, MSO always
selects ports $1$, $4$, $13$, and $16$, with the fifth port chosen
randomly from $\{6,7,10,11\}$.
Fig. 2 shows the variation of average per-port MSE versus $d$ for
$d=0.2$ and $d=0.5$. At the smaller spacing, $d=0.2$, all schemes
achieve relatively low reconstruction errors since the observed ports
provide useful spatial information for reconstructing the unobserved
channels. RBC-M achieves the lowest MSE, as it employs the true RBC
covariance matrix. OS also provides low MSE by selecting the
$J_0(\alpha D)$ kernel that most closely matches the true covariance
from the considered candidate set. The proposed HL, SL, and LOO schemes achieve reconstruction accuracy reasonably
close to the benchmark methods despite estimating the kernel directly
from only the limited noisy observations, without knowledge of $\mathbf R_{\mathrm{RBC}}$.

When the spacing increases to $d=0.5$, the reconstruction errors at
the unobserved ports rise significantly because wider separation yields less spatial information, amplifying the performance gap caused by covariance mismatch. Among the adaptive
schemes, SL provides lower reconstruction error than HL and LOO for
most unobserved ports in this setting.
In both cases, the MSE reductions at ports $1$, $4$, $13$, and $16$
result from their inclusion in every MSO observation set, while one of the ports 6, 7, 10, and 11 is randomly selected as the fifth observation port. Overall, HL provides competitive reconstruction accuracy when compared with SL and
LOO while maintaining lower computational complexity.

\subsection{Sum Rate Performance}
\label{subsec:sumrate}

In this subsection, we investigate the sum rate performance of the MU FAS after  GP reconstruction. For the selected port set $\mathcal S^\star$, let
$
\mathbf e_{\mathcal S^\star,u}
=
\mathbf h_{\mathcal S^\star,u}
-
\widehat{\mathbf h}_{\mathcal S^\star,u}
$
denote the reconstruction error of transmitter $u$. The achieved SINR
is evaluated as \cite{evm}
\begin{equation}
\resizebox{0.98\columnwidth}{!}{$\displaystyle
\mathrm{SINR}_u(\widehat{\mathbf H}_{\mathcal S^\star})
=
\frac{
P|\mathbf w_u^H\widehat{\mathbf h}_{\mathcal S^\star,u}|^2
}{
P\sum_{j\neq u}|\mathbf w_u^H\mathbf h_{\mathcal S^\star,j}|^2
+P|\mathbf w_u^H\mathbf e_{\mathcal S^\star,u}|^2
+N_0\|\mathbf w_u\|^2
}.
$}
\label{eq:evaluated_sinr}
\end{equation}
Accordingly, the achievable sum rate is
$
R(\widehat{\mathbf H}_{\mathcal S^\star})
=
B\sum_{u=1}^{U}
\log_2\!\left(
1+\mathrm{SINR}_u{(\widehat{\mathbf H}_{\mathcal S^\star})}
\right).
$
We first
consider a $4\times4$ FAS with $L=U=4$,
$G=5$, and $f=364$. The sum rate of each scheme is normalized by that achieved by PCO. 
Fig. 3 shows the variation of the normalized sum rate versus $d$. Under Rician fading in
Fig. 3(a), RBC-M achieves the highest performance
among the reconstruction-based schemes, as it is evaluated using the true
spatial covariance. Nevertheless, the proposed HL, SL, and LOO
schemes remain close to RBC-M over the considered range of $d$. As $d$ increases, the normalized sum rate
gradually decreases. In particular, as the ports
become more widely separated, reconstruction of the unobserved
channels becomes more difficult, and the resulting channel errors
affect both port selection and subsequent LMMSE detection.
Interestingly, although OS achieves a lower reconstruction MSE than
the proposed schemes in Fig.~2, its sum rate performance is comparable
to that of HL, SL, and LOO. This is because the impact of the
reconstruction error on the  sum rate depends on its
projection through the LMMSE combining vector, rather than on the
overall reconstruction MSE alone. Hence, a lower per-port MSE does not
necessarily lead to a proportional improvement in the achievable sum
rate.

A similar trend can be observed under Rayleigh fading in
Fig. 3(b). In particular, HL and SL closely follow
RBC-M over the considered port spacings. Although OS selects the candidate kernel with the smallest
element-wise covariance mismatch, it does not always achieve the
highest sum rate among the $J_0(\alpha D)$-based schemes. This is
because the sum rate depends not only on covariance
matching, but also on the resulting channel reconstruction MSE, port
selection, and LMMSE combining performance.

From a design perspective, HL is suitable when
low complexity is desired, while SL is preferable when robustness to
kernel uncertainty is more important. LOO provides a likelihood-free
alternative at higher computational cost. However, considering both performance and
complexity, HL provides the best overall trade-off.

\section{Conclusion}\label{sec:conclusion}

In this work, we developed spatial covariance adaptation methods for GP-based channel reconstruction in MU FASs when the true spatial covariance is unknown. The proposed HL, SL, and LOO schemes determine suitable kernels from limited noisy port observations, enabling subsequent port selection over the reconstructed full channel. The proposed methods achieve competitive reconstruction accuracy and sum rate performance without knowledge of the true spatial covariance. Overall, these methods provide a practical solution for MU FAS channel reconstruction under unknown spatial covariance. As a future extension, we will investigate the conditions under which GP-based channel reconstruction improves the sum rate of MU FASs, considering different channel conditions, spatial correlation characteristics, the number of observed ports, and reconstruction errors.

\bibliographystyle{IEEEtran}

\bibliography{references}

\end{document}